\documentclass[a4paper]{ifacconf}

\usepackage{graphicx,amsmath,url}
\usepackage[round]{natbib}
\usepackage{booktabs}
\usepackage{multirow}
\usepackage{makecell}
\usepackage{array}
\usepackage{colortbl}
\usepackage{threeparttable}
\usepackage{fontawesome5}
\usepackage{algorithmic}
\usepackage{algorithm}
\usepackage{amssymb,amsfonts}
\usepackage{textcomp}
\usepackage{bm}
\usepackage{soul}
\usepackage{xcolor}
\sethlcolor{yellow}

\newif\ifrevmark
\revmarkfalse
\ifrevmark
  \newcommand{\revhl}[1]{\hl{#1}}
  
  \newcommand{\revdel}[1]{\st{#1}}
\else
  \newcommand{\revhl}[1]{#1}
  
  \newcommand{\revdel}[1]{}
\fi

\def\portugues{0}
\ifx\portugues\undefined
\def\portugues{0}
\fi

\if\portugues0
  \usepackage[english]{babel}
\else
  \usepackage[spanish,brazil,english]{babel}
\fi

\usepackage[T1]{fontenc}
\usepackage[utf8]{inputenc}
\usepackage{ae}
\newcommand{\cmark}{\textcolor{green}{\checkmark}}
\newcommand{\xmark}{\textcolor{red}{\textbf{\texttimes}}}
\AtBeginDocument{\setlength{\abovedisplayskip}{3pt}\setlength{\belowdisplayskip}{3pt}}
\renewcommand{\arraystretch}{1.0}

\newcolumntype{C}[1]{>{\centering\arraybackslash}p{#1}}

\begin{document}

\begin{frontmatter}

\title{Predicting Type 2 Diabetes Mellitus Using Machine Learning: A
  Cross-Dataset Approach Based on Sociodemographic Factors}

\author[First]{Caíque Santos Lima}
\author[Second]{Gustavo P.~C.~P.~da Luz}
\author[Third]{Ana Carolina Benite Alves}

\address[First]{School of Electrical and Computer Engineering, Universidade
  Estadual de Campinas (UNICAMP), Campinas, SP, Brazil
  (e-mail: ccaique.lima@gmail.com).}
\address[Second]{Institute of Computing, Universidade Estadual de Campinas
  (UNICAMP), Campinas, SP, Brazil (e-mail: g271582@dac.unicamp.br).}
\address[Third]{School of Medical Sciences, Universidade Estadual de Campinas
  (UNICAMP), Campinas, SP, Brazil (e-mail: a165741@dac.unicamp.br).}

\renewcommand{\abstractname}{{\bf Abstract:~}}

\begin{abstract}
Diabetes is one of the leading causes of death globally, affecting the quality of life of millions and contributing to rising healthcare costs due to underreporting\revhl{, so} new tools for diagnosis, prevention, and treatment are essential. \revhl{We evaluated machine learning-based} classification algorithms to identify individuals with diabetes using only \revhl{seven} self-reported \revhl{sociodemographic and health indicators} from population samples in Brazil and the USA, collected between 2017 and 2019. \revhl{With these} easily accessible \revhl{non-clinical variables}, we tested \revhl{random forest}, LightGBM, CatBoost, XGBoost, multilayer perceptron (MLP), and \revhl{TabNet}, applying hyperparameter tuning and data balancing \revhl{through} SMOTE (Synthetic Minority Oversampling Technique) and class weighting. In the USA's BRFSS database, \revhl{CatBoost} achieved a balanced accuracy of 69.8\% and an AUC-ROC of 0.762. A key innovation \revhl{is the} cross-dataset \revhl{validation} in the Brazilian context, where models trained on the Vigitel database were tested on an independent database, the PNS\revhl{, and the} MLP achieved a balanced accuracy of 72.5\% and an AUC-ROC of 0.797, demonstrating generalizability across distinct databases. The combination of class weighting and hyperparameter tuning produced the best results, \revhl{showing that models relying exclusively on survey-based indicators} could be useful for diabetes screening and support \revhl{public health strategies, making} diabetes detection more efficient and cost-effective.

\end{abstract}


\end{frontmatter}

\section{Introduction}
\label{sec:introduction}

Noncommunicable diseases (NCDs) are multifactorial conditions, meaning that their
origin is complex and results from the interaction of various risk factors.
Instead of having a single identifiable cause, these diseases emerge from the
combination of multiple factors that, together, contribute to their development
\citep{who2010}. In recent decades, NCDs have gained prominence compared to
communicable diseases, becoming one of the greatest public health challenges
\citep{who2013}. They are responsible for approximately 41 million deaths
annually, accounting for about 74\% of all deaths worldwide \citep{who2018}.

Type 2 diabetes mellitus (T2DM) is an example of a NCD, with its complications
responsible for about 2 million deaths annually \citep{who2018}. Unlike type 1
diabetes mellitus, which is autoimmune, T2DM is strongly associated with
lifestyle habits and socioeconomic factors such as sedentarism, poor diet, and
education level \citep{IDF2021}. In the two most populous countries in the
Americas, the United States and Brazil, the prevalence of T2DM is approximately
32.2 million and 15.7 million cases, respectively. These numbers may be even
higher, as both countries are among the ten with the highest number of
undiagnosed diabetes cases, totaling about 4 million cases in the United States
and 5 million in Brazil in 2021 \citep{IDF2021}. Additionally, individuals with
T2DM have a 60\% higher risk of premature mortality compared to those without the
disease and face severe complications such as amputations, strokes, blindness,
kidney failure, and heart attacks \citep{IDF2021,Brasil2022}. The rising incidence of T2DM in recent years can be attributed to an aging
population and shifts in dietary patterns, alongside an unhealthy diet and
sedentary lifestyles. As a consequence, T2DM is directly linked to rising
healthcare costs, with global diabetes-related expenses projected to reach
US\$ 745 billion by 2030 \citep{Bloom2011,Pereda2022}. In this context, quickly
identifying individuals at risk for diabetes is essential for implementing
effective preventive strategies. However, large-scale diabetes testing presents
significant challenges, including high costs, time demands, and the potential
strain on healthcare resources \citep{Chowdhury2023}. Therefore, developing a method that enables the early identification of chronic
diseases, such as diabetes, through self-reported questionnaires could greatly
improve the capacity for early detection and intervention.

\revhl{ Thus, this work aims to present classification models based on supervised machine learning, designed to screen for individuals with T2DM and support early diagnosis using only self-reported socioeconomic and health indicators}. The models were developed using publicly
available data from population samples in Brazil and the United States, collected
between 2017 and 2019. The approach is data-driven, and the primary contributions
are: (i) training different models to predict T2DM using a dataset from the USA population; 
(ii) implementing a cross-dataset approach in Brazil, with model training on a Brazilian dataset collected between 2017 and 2018, and performance testing on a separate national dataset from 2019; 
(iii) comparing different machine learning algorithms, incorporating hyperparameter tuning and different data balancing strategies.

To achieve these objectives, this paper is structured as follows:
Section~\ref{lbl:related_works} reviews and positions this work in relation to
previous related studies. Section~\ref{lbl:methods} details the datasets used, along
with the methods employed for data processing, model construction, and evaluation
of the machine learning models. Section~\ref{lbl:results_discussion} presents the
results obtained, followed by a discussion of the most effective models. Finally,
Section~\ref{lbl:conclusion_future_works} concludes with a summary of the
findings and recommendations for future research.

\section{Related Work}
\label{lbl:related_works}

Table~\ref{tab:related_works} compares our work with key studies on diabetes classification using binary machine learning models. The Pima Indian dataset is widely used; \citet{Khanam2021} reported 88.6\% accuracy with an MLP. Using the US BRFSS survey, several studies achieved AUC-ROC 0.79–0.80 with 20–27 variables \citep{xie2019building, chowdhury2024, muhammad2025explainable}. In Brazil, \citet{silva2023modelo} used Vigitel 2015 and NHANES with 15 variables, obtaining AUC-ROC 0.772 and 0.832 respectively, while \citet{olivera2017comparison} obtained AUC-ROC 0.744 on ELSA-Brasil. 

\revhl{These studies differ in population, inputs and protocol, so we use the comparison  to locate three gaps:} (i) no cross‑dataset validation within the same country, (ii) most studies rely on 15–27 variables including costly clinical measures, and (iii) Latin America is under‑represented. Our work addresses all three by using only seven \revhl{self-reported indicators} and validating across independent Brazilian surveys (Vigitel→PNS).

\begin{table}[!htpb]
\caption{Comparison with existing studies on diabetes classification.
SV: only \revhl{self-reported} variables (no clinical/lab data).
CD: cross-dataset evaluation.
Best model in bold.
Ada: AdaBoost; Ens: Ensemble; NB: Naive Bayes; Cat: CatBoost; Tab: TabNet.}
\label{tab:related_works}

\centering
\tiny
\setlength{\tabcolsep}{2pt} 
\renewcommand{\arraystretch}{1.1}

\begin{tabular}{
  >{\raggedright\arraybackslash}p{1.3cm}
  >{\raggedright\arraybackslash}p{1.1cm}
  >{\raggedright\arraybackslash}p{0.85cm}
  >{\raggedright\arraybackslash}p{0.55cm}
  >{\raggedright\arraybackslash}p{0.25cm}
  >{\raggedright\arraybackslash}p{0.25cm}
  >{\raggedright\arraybackslash}p{1.4cm}
  >{\raggedright\arraybackslash}p{0.55cm}
  >{\raggedright\arraybackslash}p{0.55cm}
  >{\raggedright\arraybackslash}p{0.6cm}
}
\toprule
\textbf{Ref.} & \textbf{Database} & \textbf{\# samples} & \textbf{\#\ inputs}
  & \textbf{SV} & \textbf{CD} & \textbf{Models}
  & \textbf{ACC \ (\%)} & \textbf{BAA \ (\%)} & \textbf{AUC} \\
\midrule
\rowcolor{black!5}
\citet{Khanam2021}
  & Pima Indians & 768 & 5 & \xmark & \xmark
  & {\raggedright NB, RF, DT, Ada, SVM, LR, \textbf{MLP}}
  & 88.6 & -- & -- \\

\citet{xie2019building}
  & BRFSS 2014 & 138,146 & 27 & \cmark & \xmark
  & {\raggedright SVM, NB, LR,\newline \textbf{NN}, DT, RF}
  & 82.4 & -- & 0.794 \\
\rowcolor{black!5}
\citet{prasetyo2024analyzing}
  & BRFSS 2015 & 253,680 & 21 & \cmark & \xmark
  & {\raggedright NB,\newline \textbf{NN}, DT}
  & 84.7 & -- & -- \\

\citet{chowdhury2024}
  & BRFSS 2021 & 313,913 & 20 & \cmark & \xmark
  & {\raggedright LR,\newline \textbf{GB}, RF, Ada, Ens}
  & 70.3 & -- & 0.791 \\
\rowcolor{black!5}
\citet{muhammad2025explainable}
  & BRFSS 2023 & 5,634 & 21 & \cmark & \xmark
  & {\raggedright LR, SVM, KNN, DT,\newline RF, \textbf{GB}, XGB}
  & 81.5 & 61.5 & 0.796 \\

\citet{silva2023modelo}
  & {\raggedright NHANES} & 8,006 & 15 & \cmark & \xmark
  & {\raggedright RF, IsoF,\newline \textbf{DT}}
  & 87.9 & -- & 0.832 \\
\rowcolor{black!5}
\citet{silva2023modelo}
  & {\raggedright Vigitel} & 5,032 & 15 & \cmark & \xmark
  & {\raggedright RF, IsoF,\newline \textbf{DT}}
  & 83.1 & -- & 0.772 \\
\citet{olivera2017comparison}
  & ELSA 2008--10 & 12,447 & 27 & \cmark & \xmark
  & {\raggedright \textbf{LR}, KNN,\newline RF, NN, NB}
  & -- & 67.6 & 0.744 \\


\rowcolor{black!5}
\textbf{Ours (US)}
  & BRFSS 2019& 181,892 & \textbf{7} & \cmark & \cmark
  & {\raggedright MLP, RF, XGB,\newline LGBM, \textbf{Cat}, Tab}
  & -- & \textbf{69.8} & \textbf{0.762} \\

\textbf{Ours (BR)}
  & {\raggedright Vigitel \\2017-18\\PNS\\2019 } & {\raggedright 81,869 \\ 54,197} & \textbf{7} & \cmark & \cmark
  & {\raggedright MLP, RF, XGB,\newline LGBM, \textbf{MLP}, Tab}
  & -- & \textbf{72.5} & \textbf{0.797} \\

\bottomrule
\end{tabular}
\end{table}

\section{Methods}
\label{lbl:methods}

\begin{figure}[!htpb]
  \centering
  \includegraphics[width=7.5cm]{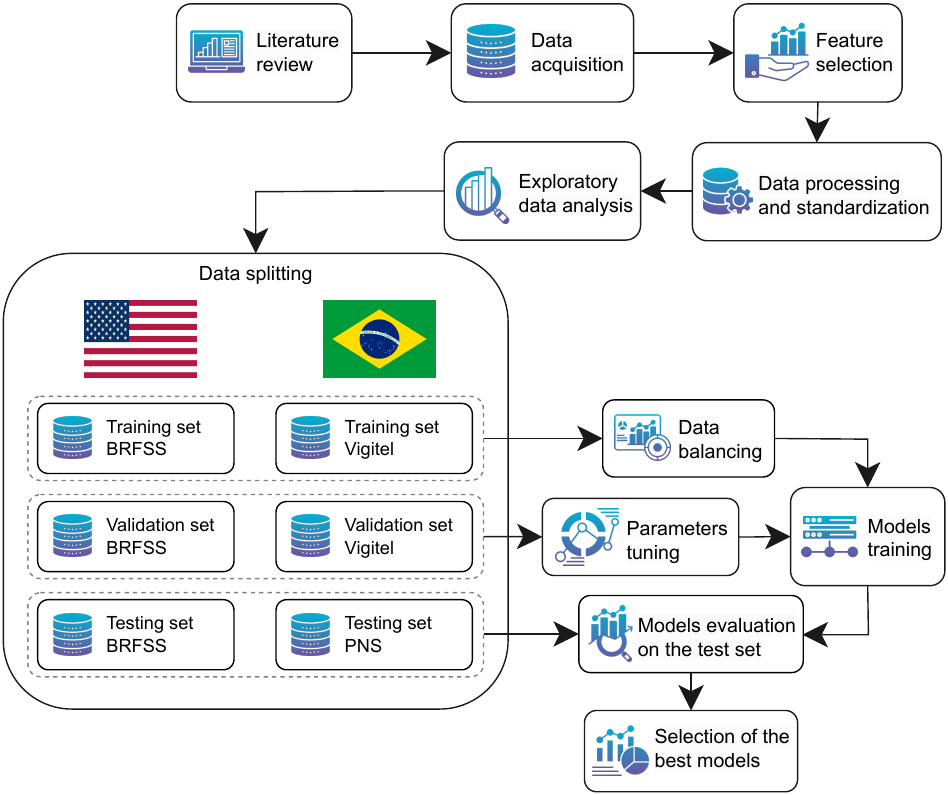}
  \caption{Workflow of the proposed method, outlining all the key steps involved
    in model development and evaluation.}
  \label{fig:method}
\end{figure}

\begin{table}[t]
\caption{Descriptive summary of BRFSS, Vigitel and PNS databases used for model development. Values are $N$ (\%); percentages rounded to integers, ``$<$1'' denotes non-zero values below 1\%; dashes indicate category not collected.}
\label{tab:desc_summary}
\centering
\tiny
\setlength{\tabcolsep}{1.5pt}
\renewcommand{\arraystretch}{0.95}
\begin{tabular}{@{}
  >{\raggedright\arraybackslash}p{1.85cm}
  >{\raggedleft\arraybackslash}p{1.25cm}
  >{\raggedleft\arraybackslash}p{1.25cm}
  >{\raggedleft\arraybackslash}p{1.25cm}
  >{\raggedleft\arraybackslash}p{1.25cm}
  >{\raggedleft\arraybackslash}p{1.25cm}
@{}}
\toprule
\multirow{2}{*}{\textbf{Feature}}
  & \multicolumn{3}{c}{\textbf{BRFSS 2019}}
  & \multicolumn{1}{c}{\textbf{Vigitel}} & \multicolumn{1}{c}{\textbf{PNS}} \\
\cmidrule(lr){2-4}\cmidrule(lr){5-5}\cmidrule(lr){6-6}
  & \multicolumn{1}{c}{\textbf{Full database}} & \multicolumn{1}{c}{\textbf{Train set}} & \multicolumn{1}{c}{\textbf{Test set}}
  & \multicolumn{1}{c}{\textbf{Train: '17--18}} & \multicolumn{1}{c}{\textbf{Test: 2019}} \\
\midrule
N (sample size)
  & 181,892 & 145,513 & 36,379 & 81,869 & 54,197 \\
\rowcolor{black!15}
\multicolumn{6}{@{}l}{\textbf{Education}} \\
Never studied      & 166\,($<$1)    & 137\,($<$1)    & 29\,($<$1)     & 1,010\,(1)    & 6,605\,(12) \\
\rowcolor{black!5}
Elementary         & 4,298\,(2)     & 3,433\,(2)     & 865\,(2)       & 5,509\,(7)    & 9\,($<$1) \\
Admission          & --             & --             & --             & 242\,($<$1)   & 1,983\,(4) \\
\rowcolor{black!5}
Junior high        & --             & --             & --             & 1,688\,(2)    & 1,612\,(3) \\
1st grade/adult    & --             & --             & --             & 9,267\,(11)   & 650\,(1) \\
\rowcolor{black!5}
Some high sch.     & 9,409\,(5)     & 7,492\,(5)     & 1,917\,(5)     & --            & -- \\
High sch. grad.    & 52,703\,(29)   & 42,224\,(29)   & 10,479\,(29)   & 28,589\,(35)  & 29,936\,(55) \\
\rowcolor{black!5}
Some college       & 51,682\,(28)   & 41,387\,(28)   & 10,295\,(28)   & --            & -- \\
College            & 63,634\,(35)   & 50,840\,(35)   & 12,794\,(35)   & 28,070\,(34)  & 9,933\,(18) \\
\rowcolor{black!5}
Postgraduate       & --             & --             & --             & 7,494\,(9)    & 3,469\,(6) \\
\rowcolor{black!15}
\multicolumn{6}{@{}l}{\textbf{Alcohol frequency}} \\
Abstinent          & 139,806\,(77)  & 111,892\,(77)  & 27,914\,(77)   & 50,771\,(62)  & 31,078\,(57) \\
\rowcolor{black!5}
$<$1\,day/month         & --             & --             & --             & 5,027\,(6)    & 2,147\,(4) \\
$<$1\,day/week         & 11,990\,(7)    & 9,563\,(7)     & 2,427\,(7)     & 5,748\,(7)    & -- \\
\rowcolor{black!5}
1--2\,day/week         & 16,505\,(9)    & 13,239\,(9)    & 3,266\,(9)     & 15,748\,(19)  & 10,813\,(20) \\
3--4\,day/week         & 6,160\,(3)     & 4,897\,(3)     & 1,263\,(3)     & 2,943\,(4)    & 1,986\,(4) \\
\rowcolor{black!5}
5--6\,day/week         & 1,064\,($<$1)  & 858\,($<$1)    & 206\,($<$1)    & 543\,($<$1)   & 454\,($<$1) \\
Every day          & 6,367\,(4)     & 5,064\,(4)     & 1,303\,(4)     & 1,089\,(1)    & 935\,(2) \\
\rowcolor{black!5}
NA                 & --             & --             & --             & --            & 6,784\,(13) \\
\rowcolor{black!15}
\multicolumn{6}{@{}l}{\textbf{Age (years)}} \\
18--24 & 79,628\,(44)   & 63,696\,(44)   & 15,932\,(44)   & 7,380\,(9)    & 3,157\,(6) \\
\rowcolor{black!5}
25--34 & 37,310\,(21)   & 29,842\,(21)   & 7,468\,(21)    & 10,034\,(12)  & 9,574\,(18) \\
35--44 & 23,896\,(13)   & 19,108\,(13)   & 4,788\,(13)    & 12,562\,(15)  & 11,993\,(22) \\
\rowcolor{black!5}
45--54 & 17,819\,(10)   & 14,239\,(10)   & 3,580\,(10)    & 14,682\,(18)  & 10,871\,(20) \\
55--64 & 13,801\,(8)    & 10,995\,(8)    & 2,806\,(8)     & 16,444\,(20)  & 9,797\,(18) \\
\rowcolor{black!5}
65+    & 9,438\,(5)     & 7,633\,(5)     & 1,805\,(5)     & 20,767\,(25)  & 8,805\,(16) \\
\rowcolor{black!15}
\multicolumn{6}{@{}l}{\textbf{High blood pressure}} \\
No  & 101,854\,(56)  & 81,537\,(56)   & 20,317\,(56)   & 55,377\,(68)  & 39,276\,(72) \\
\rowcolor{black!5}
Yes & 80,038\,(44)   & 63,976\,(44)   & 16,062\,(44)   & 26,492\,(32)  & 14,921\,(28) \\
\rowcolor{black!15}
\multicolumn{6}{@{}l}{\textbf{Physical exercise}} \\
No  & 52,554\,(29)   & 42,112\,(29)   & 10,442\,(29)   & 32,812\,(40)  & 30,323\,(56) \\
\rowcolor{black!5}
Yes & 129,338\,(71)  & 103,401\,(71)  & 25,937\,(71)   & 49,057\,(60)  & 23,874\,(44) \\
\rowcolor{black!15}
\multicolumn{6}{@{}l}{\textbf{BMI class}} \\
Underweight    & 3,633\,(2)   & 2,934\,(2)   & 699\,(2)     & 960\,(1)     & 145\,($<$1) \\
Eutrophic      & 57,267\,(31) & 45,805\,(31) & 11,462\,(32) & 34,839\,(43) & 20,352\,(38) \\
Overweight     & 67,169\,(37) & 53,682\,(37) & 13,487\,(37) & 31,365\,(38) & 22,183\,(41) \\
Obesity I      & 37,942\,(21) & 30,394\,(21) & 7,548\,(21)  & 14,468\,(18) & 11,517\,(21) \\
Obesity II     & 15,881\,(9)  & 12,698\,(9)  & 3,183\,(9)   & 237\,($<$1)  & -- \\
\rowcolor{black!15}
\multicolumn{6}{@{}l}{\textbf{Alcoholic beverage}} \\
No  & 139,806\,(77)  & 111,892\,(77)  & 27,914\,(77)   & 50,771\,(62)  & 31,078\,(57) \\
\rowcolor{black!5}
Yes & 42,086\,(23)   & 33,621\,(23)   & 8,465\,(23)    & 31,098\,(38)  & 23,119\,(43) \\
\rowcolor{black!15}
\multicolumn{6}{@{}l}{\textbf{Diabetes}} \\
No  & 153,914\,(85)  & 123,131\,(85)  & 30,783\,(85)   & 74,269\,(91)  & 49,671\,(92) \\
\rowcolor{black!5}
Yes & 27,978\,(15)   & 22,382\,(15)   & 5,596\,(15)    & 7,600\,(9)    & 4,526\,(8) \\
\bottomrule
\end{tabular}
\end{table}
The methodology employed in this study follows the CRISP-DM (Cross-Industry
Standard Process for Data Mining) framework \citep{CRISPDM2000}. Using this
approach, supervised learning classification models were developed to predict
whether a person is diabetic based on \revhl{non-clinical variables}.
Figure~\ref{fig:method} outlines the steps involved in the workflow of this
research, which are further detailed in the following subsections.

\subsection{Datasets Description}

We used three publicly available health surveys: the US Behavioral Risk Factor Surveillance System (BRFSS) 2019 (N=181,892), the Brazilian Vigitel 2017–2018 (training, N=81,869), and the Brazilian National Health Survey (PNS) 2019 (test, N=54,197). All contain self‑reported sociodemographic and health variables. The datasets are anonymised and freely accessible; Brazilian data are exempt from ethics review under CNS Resolution 510/2016.

\subsection{Dataset Preparation}

Based on the datasets available, we made a preliminary selection of variables
with the highest potential for use in the context of diabetes. These variables
were pre-processed and standardized to ensure consistency. The pre-processing
steps included handling missing data, addressing outliers, and standardizing the
categories across all datasets. For algorithms that do not inherently handle
categorical input data (such as random forests, MLP, and Tabnet neural networks),
one-hot encoding was applied. During the exploratory data analysis phase, we assessed the association between predictor variables and the outcome. The final set of seven variables was selected based on mutual information analysis \citep{Shannon1948} and expert evaluation by a nutritionist. Selecting the appropriate variables is a complex but
essential process, commonly undertaken in diabetes research
\citep{huang2007feature}. The selected variables included education level,
frequency of alcohol consumption, age range, hypertension, physical activity, BMI
class, and alcohol consumption. Additionally, we excluded samples with missing
data or responses indicating ``don't remember'' or refusal to answer. As the
datasets did not specify the type of diabetes, we also removed individuals who
reported being diagnosed with diabetes before the age of 18, as the majority of
type 1 diabetes diagnoses occur in childhood and adolescence and are considered
autoimmune diseases \citep{IDF2021,atkinson2001type}.

To develop the models using data from the USA popu\-lation, we allocated 80\% of
the data from the BRFSS database for training and reserved the remaining 20\% for
testing each trained model. We ensured that the distribution of each variable,
including the outcome variable, was balanced across both partitions, preserving
statistical similarity between the training and test sets. On the other hand, for
the Brazilian population, we used the entire Vigi\-tel database for training and
assessed model performance using the PNS database. Table~\ref{tab:desc_summary}
outlines the stratification of these databases used in model development and
evaluation, demonstrating a distribution that reflects the national populations
and ensures a well-balanced division between training and testing. Given the imbalance in the databases, with only 15.4\% of individuals in the
BRFSS database and 9.3\% in the Vigitel database reporting a diagnosis of
diabetes, we applied the Synthetic Minority Oversampling Technique (SMOTE)
\citep{Chawla2002} to the training sets to address this issue. Additionally, we
evaluated the performance of the models without data augmentation by simply
adjusting the class weights during the training process. This constitutes a
distinct approach, as data imbalance in diabetes classification is typically
addressed using SMOTE, as noted in prior studies such as
\citep{nnamoko2020efficient}.

\subsection{Modeling}

For each population, we evaluated six learning algorithms: CatBoost
\citep{Prokhorenkova2018}, LightGBM \citep{Ke2017}, XGBoost \citep{Chen2016},
random forest \citep{Breiman2001}, MLP \citep{Rumelhart1986}, and the TabNet
neural network \citep{Arik2021}. We employed 10-fold cross-validation and
Bayesian hyperparameter optimization, incorporating early stopping for model
tuning. The primary objective during training was to optimize the $F_1$-score,
selected for its ability to balance precision and recall. In health modeling, it
is essential to not only accurately identify true positives (precision) but also
to ensure that the model effectively captures true positives among individuals who
actually have the disease (recall). Overall, we compared 24 different models,
varying both the balancing strategy and the execution of hyperparameter
optimization. The selection of algorithms was based on prior related works, aiming to provide a
comprehensive comparison between classical machine learning methods, boosting
algorithms, a simple neural network model, and a more complex deep learning
architecture. For each model we performed Bayesian optimisation over key hyperparameters (e.g., learning rate, tree depth, number of estimators) using 10‑fold cross‑validation and early stopping to optimise the models.

\subsection{Performance Evaluation}

After implementing the models, we evaluated key diabetes classification metrics,
including balanced accuracy, sensitivity (recall), specificity, and AUC-ROC. For
the USA population, each model was tested using 20\% of the BRFSS database. In
Brazil, testing was performed using the PNS database, while the Brazilian models
were trained exclusively on the Vigitel database. This approach allowed us to
assess whether the trained models could generalize to new individuals, including
those from a different database than the one used for training. It is worth noting
that the data used for training the Brazilian models were from 2017 and 2018,
while testing was conducted with data from the following year, 2019. Each evaluated model has its own characteristics, and the results can vary
depending on the evaluation metrics used. Therefore, determining the best model is
not straightforward. Several factors, such as performance, model complexity, and
interpretability, must be taken into account. In terms of performance, different
classification metrics can be used for evaluation. Accuracy, the true positive
rate (recall), and the false positive rate (false alarm) are examples of relevant
metrics, particularly in healthcare. While accuracy offers an overall view of a
model's predictive capability, recall is equally important, as it reflects the
model's ability to identify a large proportion of individuals with the disease,
which is critical for diagnosis and treatment decisions. Additionally, it is
important to keep the false positive rate low to avoid misdiagnoses and
unnecessary treatments. A widely used metric in healthcare contexts that accounts
for the trade-off between the true positive rate and false positive rate is
AUC-ROC. Moreover, balanced accuracy is particularly useful in healthcare problems
involving imbalanced data, such as when the majority of the population is healthy
or in cases of rare diseases where positive samples are scarce.

\section{Results and Discussion}
\label{lbl:results_discussion}

\begin{table}[!htpb]
\caption{Predictive performance of all 24 configurations. Bal.: balancing
strategy (SMOTE or class Weight). HP: hyperparameter tuning (Base.: default,
Tuned: Bayesian). Left: USA (BRFSS 2019 split). Right: Brazil cross-dataset
(Vigitel 2017--18 $\to$ PNS 2019). Bold: best per metric per panel.
$^a$BAA: balanced accuracy. $^b$TPR: recall. $^c$TNR: specificity. $^d$AUC-ROC.}
\label{tab:results_combined}
\centering
\tiny
\setlength{\tabcolsep}{1pt}
\begin{tabular}{@{}
  >{\raggedright\arraybackslash}p{1.2cm}
  >{\centering\arraybackslash}p{0.75cm}
  >{\centering\arraybackslash}p{0.75cm}
  >{\centering\arraybackslash}p{0.65cm}
  >{\centering\arraybackslash}p{0.65cm}
  >{\centering\arraybackslash}p{0.65cm}
  >{\centering\arraybackslash}p{0.6cm}
  @{\hspace{1pt}}|@{\hspace{1pt}}
  >{\centering\arraybackslash}p{0.65cm}
  >{\centering\arraybackslash}p{0.65cm}
  >{\centering\arraybackslash}p{0.65cm}
  >{\centering\arraybackslash}p{0.6cm}
@{}}
\toprule
\multirow{2}{*}{\textbf{Model}}
  & \multirow{2}{*}{\textbf{Bal.}}
  & \multirow{2}{*}{\textbf{HP}}
  & \multicolumn{4}{c}{\textbf{USA (BRFSS)}}
  & \multicolumn{4}{c}{\textbf{Brazil (Vigitel$\to$PNS)}} \\
\cmidrule(lr){4-7}\cmidrule(lr){8-11}
  & &
  & \textbf{BAA$^a$} & \textbf{TPR$^b$} & \textbf{TNR$^c$} & \textbf{AUC$^d$}
  & \textbf{BAA$^a$} & \textbf{TPR$^b$} & \textbf{TNR$^c$} & \textbf{AUC$^d$} \\
\midrule
\rowcolor{black!5}
CatBoost
  & SMT  & Base. & 69.2 & 72.2 & 66.2 & 0.753 & 66.5 & 50.4 & 82.7 & 0.731 \\\rowcolor{black!5}
  & SMT  & Tuned & 69.0 & 70.8 & 67.2 & 0.751 & 67.6 & 54.4 & 80.7 & 0.748 \\\rowcolor{black!5}
  & WEI & Base. & \textbf{69.8} & \textbf{75.3} & 64.2 & 0.761 & 70.8 & 65.4 & 76.3 & 0.785 \\\rowcolor{black!5}
  & WEI & Tuned & \textbf{69.8} & 74.8 & 64.7 & \textbf{0.762} & 71.2 & 63.4 & 79.0 & 0.791 \\
LightGBM
  & SMT  & Base. & 69.2 & 72.3 & 66.2 & 0.754 & 67.7 & 53.8 & 81.7 & 0.755 \\
  & SMT  & Tuned & 69.0 & 71.3 & 66.6 & 0.750 & 66.5 & 51.4 & 81.6 & 0.729 \\
  & WEI & Base. & 69.6 & 74.8 & 64.3 & 0.761 & 72.3 & 71.6 & 73.0 & 0.793 \\
  & WEI & Tuned & 68.6 & 64.7 & 72.6 & 0.754 & 70.1 & 59.7 & 80.5 & 0.786 \\
\rowcolor{black!5}
XGBoost
  & SMT  & Base. & 69.2 & 71.8 & 66.5 & 0.751 & 50.4 & 15.6 & 85.2 & 0.612 \\\rowcolor{black!5}
  & SMT  & Tuned & 69.0 & 71.1 & 67.0 & 0.749 & 51.2 & 16.6 & \textbf{85.8} & 0.619 \\\rowcolor{black!5}
  & WEI & Base. & 69.5 & 74.2 & 64.8 & 0.758 & 59.4 & 34.1 & 84.7 & 0.689 \\\rowcolor{black!5}
  & WEI & Tuned & 69.5 & 70.3 & 68.6 & 0.758 & 71.4 & 66.6 & 76.3 & 0.787 \\
R. forest
  & SMT  & Base. & 69.1 & 72.5 & 65.7 & 0.749 & 67.3 & 53.4 & 81.2 & 0.734 \\
  & SMT  & Tuned & 69.0 & 72.3 & 65.8 & 0.750 & 68.4 & 56.1 & 80.6 & 0.753 \\
  & WEI & Base. & 69.3 & 73.4 & 65.2 & 0.754 & 70.2 & 62.8 & 77.6 & 0.761 \\
  & WEI & Tuned & 69.5 & 74.0 & 65.1 & 0.760 & 72.3 & 69.7 & 74.9 & 0.794 \\
\rowcolor{black!5}MLP
  & SMT  & Base. & 69.4 & 72.2 & 66.6 & 0.757 & 69.4 & 62.1 & 76.7 & 0.766 \\\rowcolor{black!5}
  & SMT  & Tuned & 69.3 & 72.7 & 65.9 & 0.754 & 65.2 & 57.4 & 73.0 & 0.696 \\\rowcolor{black!5}
  & WEI & Base. & 69.7 & 74.8 & 64.7 & \textbf{0.762} & 72.3 & \textbf{71.8} & 72.8 & 0.796 \\\rowcolor{black!5}
  & WEI & Tuned & 69.7 & 74.7 & 64.6 & \textbf{0.762} & \textbf{72.5} & 71.5 & 73.6 & \textbf{0.797} \\
TabNet
  & SMT  & Base. & 68.9 & 70.4 & 67.4 & 0.748 & 66.8 & 55.2 & 78.5 & 0.734 \\
  & SMT  & Tuned & 69.2 & 72.8 & 65.6 & 0.751 & 67.6 & 54.5 & 80.7 & 0.731 \\
  & WEI & Base. & 69.4 & 75.1 & 63.8 & 0.756 & 71.6 & 70.3 & 72.8 & 0.766 \\
  & WEI & Tuned & 68.0 & 59.7 & \textbf{76.3} & 0.746 & 66.8 & 51.4 & 82.2 & 0.671 \\
\bottomrule
\end{tabular}
\end{table}
We aimed to assess the impact of different machine learning models, as well as
the effects of data balancing techniques and hyperparameter tuning. The results
of all 24 models evaluated on each scenario are consolidated in
Table~\ref{tab:results_combined}, which presents both the USA (BRFSS) and
Brazilian (PNS) scenarios side by side. The table is organized by each model and
includes explicit columns for the class-imbalance handling strategy and whether
Bayesian hyperparameter optimization was applied, allowing a direct and systematic
comparison of these design choices. We found that training the models with class
weight adjustments (weight), rather than applying SMOTE, resulted in improved
performance. In general, models that considered the weight parameter for each
class exhibited better balanced accuracy and AUC-ROC scores. This improvement was
more noticeable in the PNS database, while the effect on the BRFSS database was
more subtle. It is important to note that while SMOTE introduces synthetic data
into the training set, potentially adding new biases, the class weighting
technique does not alter the data itself. As a result, the weighting approach
provides a more efficient training process, as the total amount of training data
remains unchanged.

Examining the BRFSS USA scenario results in Table~\ref{tab:results_combined},
overall, the models exhibited similar performance. However, CatBoost, when
combined with class weight balancing and hyperparameter tuning, stood out by
achieving the best results in terms of balanced accuracy and AUC-ROC, with values
of 69.8\% and 0.762, respectively. On the other hand, when applying the cross-dataset approach to the Brazilian
databases, we observed that the multilayer perceptron, combined with class weight
balancing and hyperparameter tuning, achieved the highest values for balanced
accuracy and AUC-ROC, reaching 72.5\% and 0.797, respectively, as shown in the
PNS Brazilian scenario columns of Table~\ref{tab:results_combined}.

In the evaluated scenarios, hyperparameter tuning generally resulted in improved
performance in terms of balanced accuracy and AUC-ROC for most models, including
the top-performing ones. However, in some cases, this process did not yield
performance improvements. It is important to emphasize that, despite being
computationally expensive, hyperparameter tuning can enhance model performance,
even by just a few percentage points, which is highly relevant in the healthcare
context. Most of the studies we reviewed do not report the balanced accuracy of their
models, despite acknowledging that the datasets used were imbalanced, with a lower
proportion of diabetic individuals. In some cases, AUC-ROC values are also not
provided, which complicates direct comparisons with our results. However, it is
important to note that our method achieved results similar to those of these
studies (as shown in Table~\ref{tab:related_works}), with the added advantage of
using only seven \revhl{self-reported} variables. Furthermore, we evaluated performance
using a cross-dataset approach, making our study the first to adopt this strategy.
This demonstrates the feasibility of applying the same model to populations from
different datasets, utilizing only \revhl{self-reported indicators} that can be
influenced by the local sociocultural context.

It is important to emphasize that our work is based exclusively on \revhl{non-clinical,
self-reported variables} and, primarily, on boosting algorithms, which are known for their strong
performance in classification tasks involving tabular data, often outperforming
more complex deep learning models \citep{shwartz2022tabular}. While the diagnosis
of diabetes ultimately requires clinical tests and a doctor's evaluation, our
models can serve as effective screening tools and support public health
initiatives. Since they rely solely on \revhl{self-reported survey variables}
that are easily accessible, these models can be applied to health surveillance
databases, offering valuable insights for the development of \revhl{new} public policies and
decision-making by health managers.

\section{Conclusion and Future Work}
\label{lbl:conclusion_future_works}

T2DM is a chronic and multifactorial disease, the full causes of which remain not
entirely understood. Its high global prevalence is concerning, with a significant
number of cases still undiagnosed. This study aims to make a substantial
contribution to the early and effective identification of T2DM using only \revhl{self-reported sociodemographic and health indicators}. The methods presented are notable for
    their use of databases from both the United States and Brazil\footnote{Datasets used in this study are publicly available: BRFSS 2019 at \url{https://cdc.gov/brfss}, Vigitel 2017-2018 at \url{https://svs.aids.gov.br/download/Vigitel/}, and PNS 2019 at \url{https://ibge.gov.br/estatisticas/downloads-estatisticas.html?caminho=PNS/2019/Microdados/Dados}. \revhl{The code necessary to replicate all results is publicly available at} \url{https://github.com/gustavo-luz/predicting-t2dm-cross-dataset}.}, incorporating just
seven variables. This streamlined approach enhances integration with new datasets
and improves the compatibility of the data. Furthermore, by employing a
cross-dataset approach, we demonstrate the feasibility of transferring knowledge
gained from one database to another within the same country. To achieve this, we
trained our models using the Vigitel database from 2017 to 2018 and evaluated
their performance the following year, using the 2019 PNS database.

In the analysis of the USA database, BRFSS, the CatBoost model delivered the best
performance, achieving a balanced accuracy of 69.8\% and an AUC-ROC of 0.762,
through the use of class weight balancing and hyperparameter tuning. In Brazil,
the MLP model achieved a balanced accuracy of 72.5\% and an AUC-ROC of 0.797.
These outcomes highlight the potential for training mo\-dels to predict T2DM with
good performance using only class weights for balancing. Furthermore,
hyperparameter tuning for model adjustment is relevant and can yield better
results. These findings suggest that, by leveraging \revhl{self-reported indicators already}
present in various health surveillance databases, the developed models
can serve as effective tools for T2DM prediction. They can function as valuable
screening instruments for diabetes and support public health efforts, with the
added benefit of not relying on clinical data, which is often invasive, costly,
and harder to obtain.

The findings are promising, but further research is necessary to gain a deeper
understanding of how each variable contributes to the classification of the
disease across di\-fferent populations. Therefore, future studies should focus on a
detailed analysis of the role each factor plays in diabetes classification,
potentially utilizing techniques like SHAP (SHapley Additive exPlanations)
\citep{lundbergunified}. \revhl{All models evaluated here are compatible with
such post-hoc techniques, and the reduced input space keeps the resulting explanations compact and readable by
domain experts.} This approach not only enhances the interpretability of
the model predictions but also helps build trust in the method among healthcare
professionals and patients. \revhl{Calibrating probabilities and threshold selection are left as future work.} It is important to emphasize that while the results
generated by these models are valuable, they do not replace clinical tests or
medical evaluations for diagnosing T2DM. Instead, they should be viewed as
complementary tools that can assist in disease management and epidemiological
surveillance. Additionally, future studies could explore not only the positive impact on disease
diagnosis but also the potential cost reductions in healthcare resulting from the
adoption of models focused on early case identification. Research demonstrating
how intelligent solutions can reduce healthcare expenses by complementing
diagnostic and treatment efforts is highly valuable. In this context, machine
learning techniques can play an increasingly significant role in enhancing public
health outcomes, improving the efficiency of healthcare systems, and promoting the
overall well-being of the po\-pulation.

\section*{Acknowledgements}
This work was supported in part by the Ministry of Science, Technology, and
Innovation of Brazil (MCTI), with resources granted by Federal Law 8.248 of
October 23, 1991, through the Priority National Innovation Program administered
by Softex (PPI-Softex) under Grant 01245.003479/2024-10; and in part by the
Coordination for the Improvement of Higher Education Personnel-Brazil (CAPES)
under Grant 88887.999360/2024-00.

\bibliography{compact}

\end{document}